\documentclass[conference]{IEEEtran}
\IEEEoverridecommandlockouts

\usepackage{cite}
\usepackage{amsmath,amssymb,amsfonts}
\usepackage{algorithmic}
\usepackage{graphicx}
\usepackage{textcomp}
\usepackage{xcolor}
\usepackage{subcaption}
\usepackage{graphicx}
\usepackage{subcaption}
\usepackage{upgreek}
\def\BibTeX{{\rm B\kern-.05em{\sc i\kern-.025em b}\kern-.08em
    T\kern-.1667em\lower.7ex\hbox{E}\kern-.125emX}}
\newcommand{\yesicon}{\raisebox{-0.15\baselineskip}{\includegraphics[height=1\baselineskip]{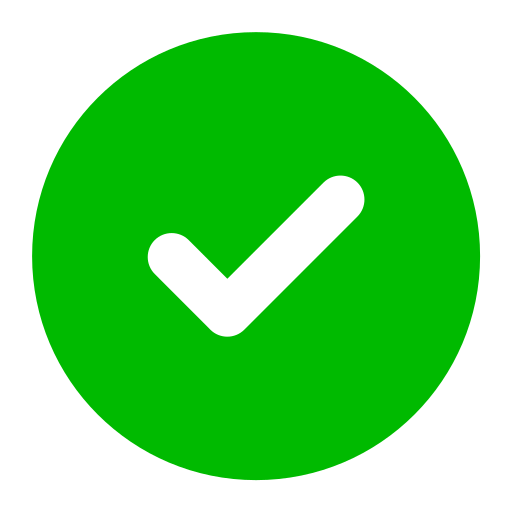}}}
\newcommand{\noicon}{\raisebox{-0.15\baselineskip}{\includegraphics[height=1\baselineskip]{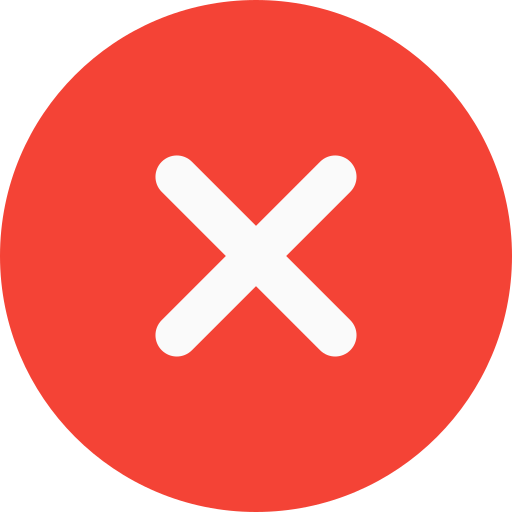}}}

\usepackage[norelsize, linesnumbered, ruled, lined, boxed, commentsnumbered, noend]{algorithm2e}

\usepackage{hyperref}
\usepackage{booktabs}
\usepackage{amsmath}
\usepackage{comment}
\usepackage{multirow}
\usepackage{array} 
\usepackage[table]{xcolor}
\usepackage{footmisc}

\usepackage{booktabs}
\usepackage{array}
\usepackage{xcolor}

\usepackage[font=small,skip=3pt]{caption}
\usepackage{setspace}

\usepackage{fancyhdr}
\newcommand{\CheckSim}{\operatorname{CheckSim}}
\def\BibTeX{{\rm B\kern-.05em{\sc i\kern-.025em b}\kern-.08em
    T\kern-.1667em\lower.7ex\hbox{E}\kern-.125emX}}

\begin{document}

\title{DriveCache: On-Board Compute Caching for Scalable Vehicular Edge Computing Networks
}

\author{
Suvarthi Sarkar\thanks{Corresponding author: Suvarthi Sarkar (s.sarkar@iitg.ac.in)}, 
Aditya Gupta, 
Salil Kashyap, 
Aryabartta Sahu\\
Indian Institute of Technology Guwahati, India.
Emails: \{s.sarkar, adityag2001, salilkashyap, asahu\}@iitg.ac.in
}

\maketitle

\begin{abstract}
The growing demand for autonomous vehicles (AVs) has led to a surge in real-time sensor data. This demands high computational power for safe navigation. Vehicular edge computing (VEC) enables AVs to offload such computational tasks to roadside base stations (BSs), but frequent redundant processing of similar scenes unnecessarily increases latency, energy use, and limits scalability. This paper proposes \textit{DriveCache}, a compute caching-enabled framework that performs on-board computational reuse in AVs. Unlike traditional methods of compute caching, where caching occurs only at the BS, \textit{DriveCache} introduces a lightweight profile-based similarity-matching module on the vehicle. Each AV pre-downloads video data and the corresponding perception outputs for to-be-travelled routes if not cached. During travel, the AV compares real-time frames with pre-downloaded frames indexed by location and direction. Similar frames reuse pre-downloaded results, while dissimilar ones are sent to the BS for YOLO-based object detection and depth estimation. This approach reduces redundant offloading, is computationally efficient, requires minimal on-board processing resources, and lowers average latency and energy consumption. It also improves BS scalability by reducing the request load from AVs, making it a practical, low-overhead, and easily deployable enhancement to existing VEC systems. Based on our experiments on a real-world testbed, \textit{DriveCache} reduces overall mean latency by 66.26-78.22\% and increases the scalability of BS bandwidth and processing by 3.94-6.75 times compared to vanilla VEC without AV-side caching and pre-processing across diverse road and traffic scenarios.

\end{abstract}

\setstretch{0.96}

\section{Introduction}

The autonomous vehicle (AV) industry is advancing rapidly, with the ultimate goal of achieving \textit{Level 5 autonomy}, where vehicles can drive themselves entirely without human supervision. Currently, most AV systems operate at \textit{Level 3.5}, where limited human intervention is still required in specific driving scenarios.  
To perceive and interpret their surroundings, AVs rely on a diverse set of sensors such as cameras, Light Detection and Rangings (LiDARs), radars, and ultrasonic sensors. A typical AV integrates anywhere in between 3 to 15 such sensors, depending on its model and functionality \cite{Liu21}. These sensors continuously generate massive volumes of data that must be processed in real time to make safe driving decisions \cite{SARKAR2025107850}. As the level of autonomy increases, both the volume of sensor data and the computational demand grow exponentially.  

To handle this growing demand, two strategies are common: (i) on-board high-performance chips on the vehicles, which enables local processing, however significantly increases per-vehicle cost and on-board energy usage; and (ii) offloading compute-intensive tasks to nearby roadside base stations (BSs) with powerful servers and high-speed, low-latency connectivity \cite{work2}. This paradigm, known as \textit{vehicular edge computing}, allows vehicles to share computing infrastructure, improving cost-effectiveness and scalability. However, autonomous driving is safety-critical, and \textit{latency is a key constraint}: decisions must be made within the human reflex window (typically 0.5 s \cite{reaction_time}). Thus, even with offloading, end-to-end processing and response times must remain within this budget. In a \textit{Vehicular Edge Computing Network (VECN)}, AVs act as clients that offload such computational workloads (\textit{tasks}) to BSs for real-time execution.

\begin{figure} [tb!]
    \begin{subfigure}[b]{0.25\textwidth}
        \centering
        \includegraphics[scale=.035]{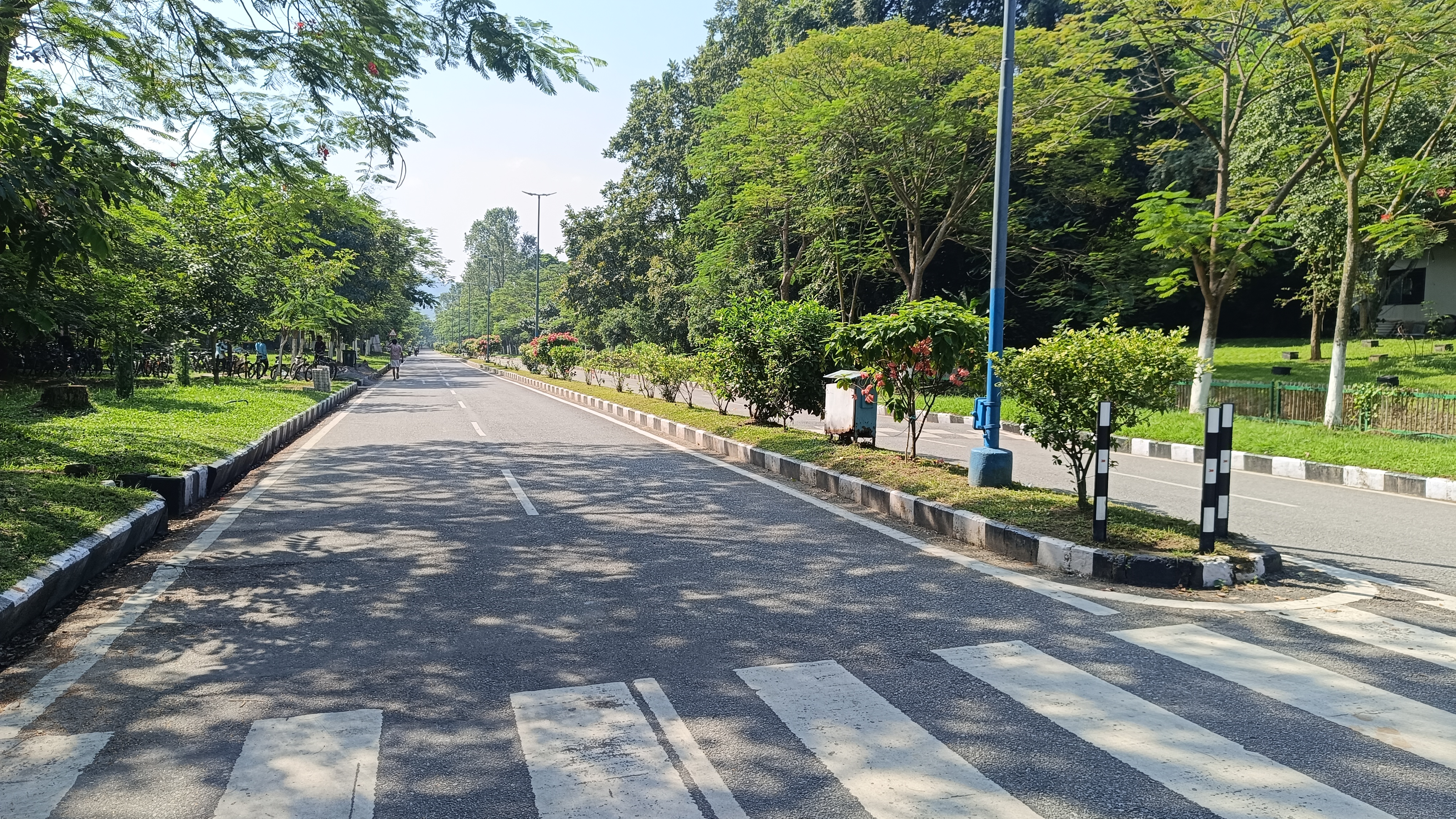}
    \end{subfigure}
    \hfill
    \begin{subfigure}[b]{0.23\textwidth}
        \centering
        \includegraphics[scale=.08]{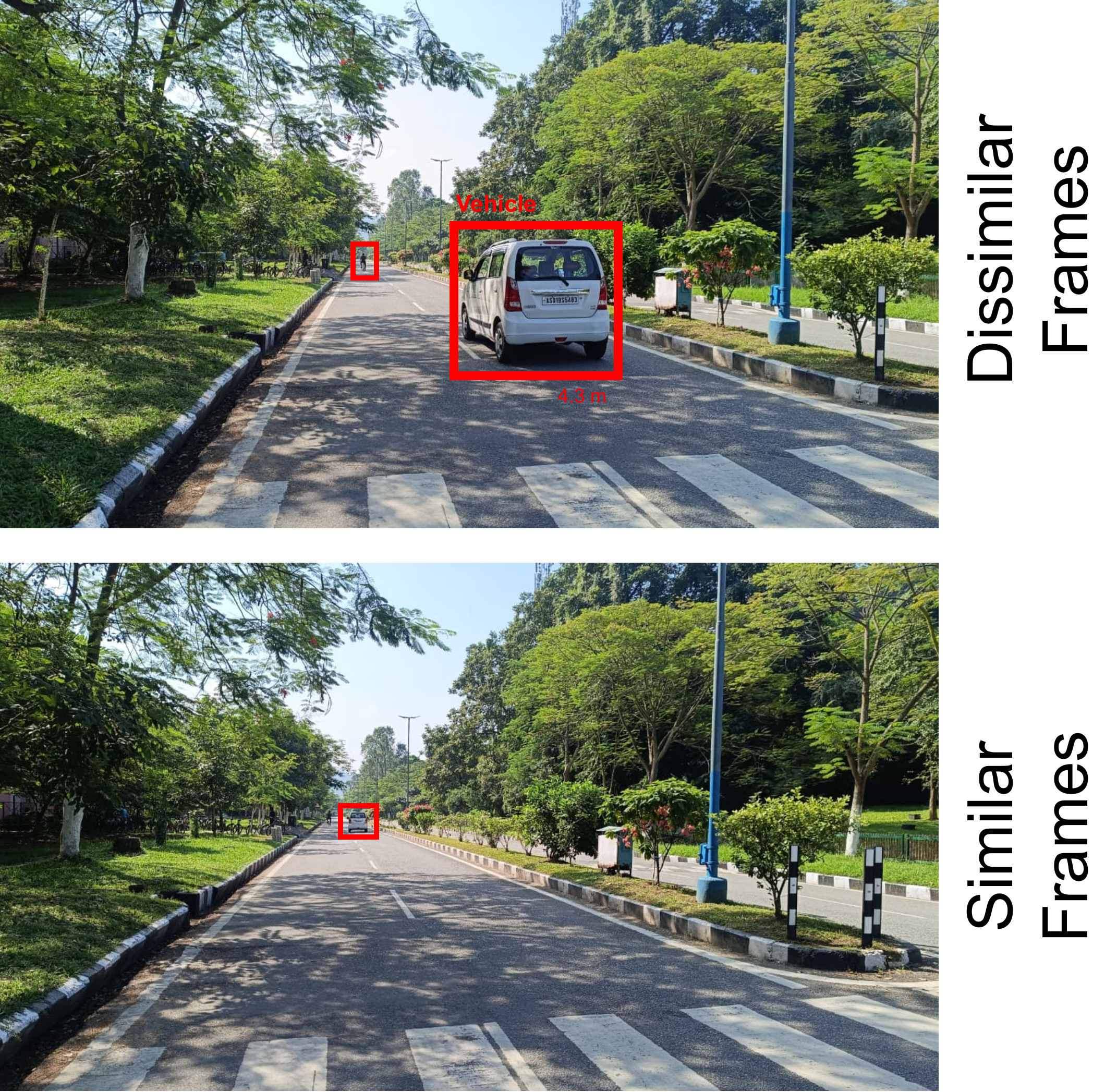}
    \end{subfigure}
\caption{\footnotesize 
Example showing visual similarity and dissimilarity between real-time autonomous vehicle footage and cached video frame data corresponding to the same geographic location. The image on the left represents the cached video frame stored in the repository. The top-right image shows a dissimilar real-time frame captured at the same location, while the bottom-right image presents a visually similar frame that closely matches the cached data.}
\vspace{-.2cm}

    \label{fig:example}
\end{figure}

In this paper, we focus on optimization for efficient computation offloading of VECN, commonly referred to as \textit{computational caching}. Compute caching is the reuse of previously computed results for similar inputs to avoid redundant computation, thereby reducing latency and resource usage. Prior work shows that a large fraction of vehicular perception workloads (e.g., object detection, semantic segmentation, and 3D scene reconstruction) repeat under similar driving conditions~\cite{cache}. Because BSs are deployed at fixed locations, the sensory data they process largely comes from vehicles within the same geographic neighborhood. Therefore, different AVs often observe comparable scenes on the same road segments, resulting in substantial redundancy in tasks offloaded to the BS. Caching and reusing previously computed results for similar inputs can avoid this redundant processing, reducing both energy consumption and end-to-end latency. \autoref{fig:example} shows an example of similar and dissimilar frames captured at the same geo-location.

This work focuses on \textit{camera-based data}, which is central to modern AV perception pipelines. For example, Tesla vehicles primarily rely on camera sensors instead of LiDAR to interpret their surroundings\footnote{\href{https://www.youtube.com/watch?v=IQJL3htsDyQ}{https://www.youtube.com/watch?v=IQJL3htsDyQ}} \cite{tesla2025transitioning}. In our framework, each BS maintains a \textit{video repository} consisting of route videos represented as sequences of frames. Each frame is geo-tagged with its location (e.g., coordinates) and travel direction, and captures the road context within the BS coverage region. 

Although an AV may traverse multiple routes in a city, a subset is typically travelled frequently (e.g., daily commutes). Thus, before a trip, the AV pre-downloads geo-tagged cached frames (and their precomputed perception outputs) for these route segments and stores them in on-board secondary memory if they are not already stored. During travel on such familiar roads, the AV captures live frames and compares each one against the corresponding pre-downloaded frame matched by geo-location and direction. If the frames are found to be similar, the AV reuses the cached perception output; otherwise, it offloads the live frame to the BS for fresh computation (e.g., YOLO (You only Look Once) -based object detection and depth estimation \cite{yolov11}) and uses the returned result. Unlike BS-side caching, \textit{DriveCache} performs the comparison and cache-hit decision on the AV, reducing unnecessary offloading and BS compute load.

This design integrates seamlessly into existing VEC pipelines, reducing redundant computation and communication without modifying the BS infrastructure. By filtering offloads on-board, it lowers energy consumption, reduces bandwidth usage, and improves scalability. Since power accounts for a large fraction of server operating costs, shifting reuse to the AV also offers economic and environmental benefits. This paper makes the following contributions:
\begin{enumerate}
    \item  \textit{On-board profile based similarity matching and compute caching for vehicular edge perception:} We introduce \textit{DriveCache}, an on-board compute caching framework with a lightweight similarity matching mechanism that leverages the AV’s location and travel direction to locally decide whether a perception task should be offloaded to the edge or served using cached results, thereby filtering redundant requests before they consume network and base-station compute resources.
    \item  \textit{A practical two-mode reuse strategy combining spatial and temporal redundancy:} We design a two-mode caching strategy that exploits (i) spatial redundancy across trips using geo-aligned pre-downloaded frames and (ii) short-term temporal redundancy within a trip via a bounded \texttt{LIVE\_WINDOW} mechanism, improving robustness under dynamic traffic and appearance changes.
    \item  \textit{A conservative, safety-aware similarity decision framework:} We formulate cache reuse as an adaptive video frame offloading problem to decide similarity threshold value, and explicitly prioritising near-zero false positives relative to a BS-side YOLO perception data \cite{yolov11}, and demonstrate adaptive thresholding that enforces a strict safety envelope.
    \item  \textit{A lightweight, deployable similarity pipeline for real-time AV operation:}  We evaluate multiple similarity-model options and show that histogram-based matching achieves comparable reuse decisions to ML-based alternatives at an order-of-magnitude lower latency, making it suitable for on-board, real-time deployment.
    \item \textit{End-to-end evaluation on a physical AV–BS testbed:} We implement \textit{DriveCache} on a two-node AV-BS testbed with real driving videos and GPU-based edge inference. Across diverse road, traffic, and lighting conditions, \textit{DriveCache} reduces mean latency by 66.26-78.22\% and improves BS bandwidth/compute scalability by 3.94-6.75 times compared to vanilla VEC without AV-side caching and pre-processing.

\end{enumerate}

\section{Literature Review}

In this section, we categorize prior work on compute caching into two classes: (a) BS-only schemes that perform compute caching at the BS or edge server, and (b) hybrid BS along with AV compute caching schemes where both BSs and AVs cache content, often enabling V2V reuse.

\subsection{BS-only Compute Caching}

Li \textit{et al.}~\cite{LiYumei2023} proposed joint optimization of cache placement and task offloading across cooperating mobile edge compute servers using a multi-objective artificial bee colony method, improving hit ratio and end-to-end latency. Qiu \textit{et al.}~\cite{QIU2025} proposed co-optimized service caching and offloading under mobility by caching services at edge servers and fetching uncached ones from the cloud, reducing delay, energy, and load imbalance. Zhou \textit{et al.}~\cite{ZhouWenqi2023} proposed maximization of edge-server profit by jointly optimizing caching and offloading using a cross-entropy search, balancing local and offloaded execution under quality of experience (QoE) constraints with low complexity.

Khodaparas \textit{et al.}~\cite{Khodaparas2024} proposed caching content at BS and fog nodes and used federated LSTM-based popularity prediction to coordinate placement, improving hit rate and reducing delay. Kim \textit{et al.}~\cite{Kim2025} developed a cooperative service caching scheme that forwards tasks to edge nodes or to the cloud to bypass congestion and reduce waiting delay. Tang \textit{et al.}~\cite{Tang2021} studied cache-enabled task offloading at an edge server, considered transmitting only parameters for cached tasks (without V2V) and reducing latency when compared to no-cache, while approaching the performance obtained via a genetic algorithm. Ye \textit{et al.}~\cite{Ye2023} presented joint optimization of offloading, BS caching, and blockchain consensus using an Asynchronous Advantage Actor-Critic agent (A3C), keeping retrieval BS-centric and updating caches based on popularity to reduce energy and overhead while maintaining throughput.

\subsection{Hybrid BS along with AV Compute Caching}
Zhang \textit{et al.}~\cite{Zhang2024} introduced a joint service caching and task offloading in vehicular social networks, where access points coordinate vehicle groups, select cached services via stable matching, and choose offloading using discrete cuckoo search. Ling \textit{et al.}~\cite{Ling2024} designed a cooperative caching framework for 6G V2X that combines Gibbs-sampling–based demand forecasting with Deep Reinforcement Learning (DRL) based cache placement, enabling caching at both BSs and AVs with V2V sharing to reduce delay and increase hit ratio. Zhu \textit{et al.}~\cite{ZHU2024} presented a dual-timescale VEC cache controller using an informer predictor and improved A3C to minimize storage and access cost, with caching and retrievals chosen across vehicle/edge/cloud and retrieval. Zhu \textit{et al.}~\cite{ZHU2025} extended this concept and improved A3C with Deep Neural Network (DNN) partitioning to jointly optimize caching and offloading on two time scales, reducing end-to-end delay over standard DRL baselines.

\subsection{Uniqueness of Proposed Work}
This work enriches the compute-caching literature by relocating cache management to the AV’s on-board unit (OBU), thereby reducing BS-side runtime orchestration and V2V coordination. By proactively pre-downloading geo-tagged compute results and performing lightweight on-board matching, \textit{DriveCache} filters redundant requests before they reach the BS, reducing BS load and helping meet strict latency targets.

\begin{figure}
    \centering
    \includegraphics[scale=0.52]{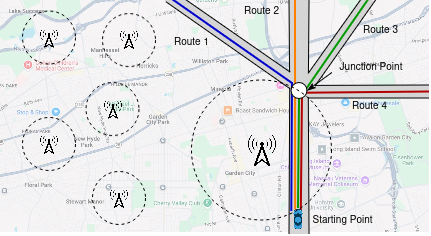}
\caption{\footnotesize
Illustration of a city map with multiple BSs and their coverage zones (dashed circles); for clarity, we focus on a single BS. 
An AV starts from a fixed origin and follows one of four recurring routes (Route~1 in blue, Route~2 in orange, Route~3 in green, Route~4 in red). 
Since the segment from the origin to the junction is shared across all routes, the AV can pre-download the geo-tagged frames for this common segment and apply \textit{DriveCache} along it.}
\vspace{-.2cm}

    \label{fig:architecture}
\end{figure}
\section{System Model and Problem Statement}

We consider a smart-city VECN in which multiple AVs traverse urban roads and interact with roadside BSs. Each BS is provisioned with high-performance computing resources and local storage, enabling it to execute perception workloads offloaded by nearby vehicles. For clarity of exposition, we present the system model for a single-BS setting; the proposed approach extends directly to multi-BS deployments by applying the same procedure within each BS coverage region. \autoref{fig:architecture} shows an example of a deployment scenario.

\textit{Motivation:} From an economic perspective, caching-enabled scalability creates a \textit{win-win} for both AV users and the VECN. Compute caching using pre-downloaded geo-tagged video reduces the BS-side compute load per AV, enabling the BS to serve more AVs with the same hardware while lowering the per-vehicle fee and still increasing total revenue.

Consider a BS serving \(100\) AVs, each generating \(10\) tasks/s (\(1000\) tasks/s total). With a compute-cache hit rate of \(79.2\%\) (number chosen based on our results), only \(20.8\%\) of tasks require BS execution, reducing the effective workload to \(0.208 \times 1000 \approx 208\) tasks/s (vs.\ \(1000\) tasks/s without caching). With a fixed BS capacity of \(1000\) tasks/s, the BS can thus support \(\frac{1000}{208} \approx 4.8\times\) more AVs, i.e., \(\approx 480\) AVs. Even if the per-AV fee drops from \(1\) to \(0.5\) units (a \(50\%\) discount), total revenue increases to \(0.5 \times 480 = 240\) units (vs.\ \(100\)), i.e., a \(140\%\) gain. Thus, AVs pay less while the VECN operator earns more due to higher service capacity.

\subsection{Vehicle Model}

Let $\mathcal{V}=\{V^1,V^2,\dots,V^{|\mathcal{V}|}\}$ denote the set of AVs in the network. Each vehicle $V^v \in \mathcal{V}$ captures a sequence of live camera frames while travelling from a source to a destination, denoted by
$\mathcal{F}^v = \{f^{\text{live},v}_1, f^{\text{live},v}_2, \dots, f^{\text{live},v}_N\}$.
The frame index $i \in \{1,2,\cdots, N\}$ corresponds to the vehicle's progression along the route and its geographical location (geo-tag).

In the conventional VEC setting, every captured frame is offloaded to the BS for perception (e.g., object detection and depth estimation), and the results are returned to the AV for decision-making. On the AV side, a lightweight, low-accuracy object and depth detection model runs on the on-board processing unit in parallel with frame offloading. If the inference result for an offloaded frame is not received from the BS within the reaction-time deadline, the AV falls back to the locally computed low-accuracy result to ensure timely decision-making.

Let $r^v$ denote the \textit{request rate} of vehicle $V^v$, defined as the number of frames offloaded per unit time:

{
\begin{equation}
    r^v = \frac{N}{T},
\end{equation}}

where $N$ is the total number of frames captured during the trip and $T$ is the corresponding travel time. The request rate, therefore, quantifies how frequently an AV generates BS computation requests under the baseline (no-caching) operation.

\subsection{Compute Cache Model}
We assume that the BS maintains a repository of previously processed route frames collected from earlier AV traversals in the same route. The cached (pre-downloaded) frames for a route are denoted as:

{
\begin{equation}
\mathcal{F}^{BS}=\{f^{\text{pd},BS}_1, f^{\text{pd},BS}_2,\dots,f^{\text{pd},BS}_N\},
\end{equation}}
where superscript ``pd" denotes pre-downloaded content and index $i$ corresponds to a geo-tagged location along the route. The number of frames $N$ depends on vehicle speed and camera capture rate (higher speed typically yields fewer frames over the same distance).

For vehicle $V^v$ with live frames $\mathcal{F}^v$, \textit{DriveCache} compares each live frame at geo-index $i$ with its corresponding pre-downloaded cached frame from $\mathcal{F}^{BS}$. Let $T_{\text{Sim\_Check}}(i)$ denote the on-board similarity evaluation time for the $i^{\text{th}}$ frame, $T_{\text{tans}}(i)$ denotes the two-way communication time (uplink + downlink) between the AV and the BS, and $T_{\text{YOLO}}(i)$ denotes the time taken by BS to make a decision based on YOLO for $i^{\text{th}}$ frame. The per-frame processing time under \textit{DriveCache}, denoted by \(T_{\text{DriveCache}}(i)\), is defined as:

\begingroup
\footnotesize
\begin{equation}
T_{\text{DriveCache}}(i)=
\begin{cases}
T_{\text{Sim\_Check}}(i), & \text{compute cache hit},\\[2pt]
T_{\text{Sim\_Check}}(i) + T_{\text{tans}}(i) + T_{\text{YOLO}}(i), & \text{comp. cache miss}
\end{cases}
\end{equation}
\endgroup

In contrast, without caching, every frame is offloaded to the BS. The per-frame processing time is denoted as $T_{\text{No\_DriveCache}}$ and is defined as:

{
\begin{equation}
T_{\text{No\_DriveCache}}(i)=T_{\text{tans}}+T_{\text{YOLO}}.
\end{equation}}

We define a binary variable $x^v_i$ indicating whether the $i$-th frame triggers BS computation as follows:

{
\begin{equation}
x^v_i=
\begin{cases}
0, & \text{cache hit},\\
1, & \text{cache miss}
\end{cases}
\end{equation}}

So, the effective BS request rate under \textit{DriveCache} is given by:

{
\begin{equation}
r^v_{\text{pd}}=\frac{\sum_{i=1}^{N} x^v_i}{N}\cdot r^v,
\end{equation}}

i.e., only cache-miss frames are forwarded to the BS. Since some frames are served via cache hits, $r^v_{\text{pd}}\leq r^v$, enabling a fixed-capacity BS to serve more vehicles concurrently.

\textit{Latency constraint:} For safe operation, the per-frame end-to-end delay must remain within the human response time ($T_{human}$). Since $T_{\text{DriveCache}}(i)$ follows the compute cache hit/miss cases above, we require that the worst-case per-frame processing time is bounded as:

{
\begin{equation}
\max_i \, T_{\text{DriveCache}}(i) \;<\; T_{\text{human}}
\end{equation}}

If this constraint is violated, delayed perception may lead to unsafe control actions and potentially cause an accident.

\subsection{Scalability Analysis and Optimization Goal}

Let $C^{BS}_{\max}$ denote the maximum computational capacity of the BS. In the baseline scenario without \textit{DriveCache}, every captured frame is offloaded to the BS. Accordingly, the BS can support a number of vehicles proportional to its compute capacity divided by the per-vehicle compute demand, i.e., $\frac{C^{BS}_{\max}}{r^v \cdot c}$, where $r^v$ is the AV request rate (frames/s) and $c$ is the average BS computational cost per frame.

Let $b$ denote the average uplink data size per offloaded frame (bits). Without caching, each vehicle offloads all captured frames, resulting in a per-vehicle uplink bandwidth consumption of $r^v \cdot b$ bits/s.

With \textit{DriveCache}, only compute cache-miss frames are offloaded, reducing the effective request rate to $r^v_{\text{pd}} \le r^v$. Under the same compute capacity constraint, the BS can therefore support $\frac{C^{BS}_{\max}}{r^v_{\text{pd}} \cdot c}$ vehicles. The resulting \textit{compute-scalability gain}, denoted by $S_c$, is defined as:

{
\begin{equation}
S_c
=
\left(\frac{C^{BS}_{\max}}{r^v_{\text{pd}}}\right)
\Big/
\left(\frac{C^{BS}_{\max}}{r^v}\right)
=
\frac{r^v}{r^v_{\text{pd}}}
\end{equation}
}

Bandwidth savings accrue differently because \textit{DriveCache} involves a one-time pre-download of route data, followed by reduced uplink usage during repeated trips. Let $\upchi$ denote the number of trips over the same route. The total uplink bandwidth consumption across $\upchi$ trips is
$
B^v_{\text{pd}} =
\bigl(r^v + (\upchi-1)\, r^v_{\text{pd}}\bigr)\cdot b,
$
where the first term corresponds to the pre-download before the initial trip, and the second term captures the reduced uplink transmissions during the remaining $\upchi-1$ trips.

Accordingly, the \textit{bandwidth gain} over $\upchi$ trips is given by:

{
\begin{equation}
S_b
=
\frac{\upchi \cdot r^v \cdot b}
{\bigl(r^v + (\upchi-1)\, r^v_{\text{pd}}\bigr)\cdot b}
=
\frac{\upchi \cdot r^v}
{r^v + (\upchi-1)\, r^v_{\text{pd}}}
\end{equation}}

This formulation shows that reducing the effective request rate $r^v_{\text{pd}}$ simultaneously improves BS compute scalability and uplink bandwidth efficiency, with the bandwidth benefits becoming increasingly pronounced as the number of repeated trips increases.

\noindent\textit{Optimization objective:}
The system aims to jointly maximize compute and bandwidth scalability under fixed BS resources:

{
\begin{equation}
\max \; \{S_c,\, S_b\}
\quad \text{subject to } C^{BS}_{\max}
\end{equation}}
and equivalently under a fixed BS backhaul/uplink budget $B^{BS}_{\max}$.

Finally, while the above formulation applies to a general multi-BS, multi-AV setting, the later section details the \textit{DriveCache} operation from the perspective of a single AV interacting with a single BS, assuming that the pre-downloaded route content has already been determined.

\section{Solution Approach}

\subsection{Design Rationale}

\subsubsection{Why the proposed module is executed on the AV}
In BS-centric matching schemes, each live frame must still be transmitted to the BS before a reuse decision can be made, which wastes uplink bandwidth and BS resources for frames that could have been filtered earlier. We therefore execute the similarity check on the AV. If the AV routes are often repetitive (e.g., daily commutes), the vehicle can pre-download geo-tagged frames and their perception outputs for frequently travelled segments. During the trip, the AV compares each live frame with its geo-aligned cached counterpart on board. Similar frames reuse cached results locally, while only dissimilar frames are offloaded for fresh inference. This \emph{early filtering} reduces communication and BS load, lowers end-to-end latency, and improves scalability, while adding negligible on-board overhead due to the lightweight histogram-based design.

\subsubsection{Similarity-model options and our choice}
A key design decision in \textit{DriveCache} is the similarity model used to decide whether cached perception results can be reused. In practice, four classes of similarity models are plausible: (i) pixel-level metrics (e.g. Mean Squared Error (MSE) or Peak Signal-to-Noise Ratio (PSNR)), (ii) edge or boundary-based comparisons, (iii) histogram-based matching, and (iv) learned feature embeddings like Convolutional Neural Network (CNN) and Vision Transformer (ViT) \cite{hist_1, hist_2, survey_1, survey_2, survey_3}.

Pixel-level methods are computationally simple, but unreliable for driving videos because small viewpoint shifts (like lane position, lateral offset, pitch/yaw, vibration) and illumination changes break the one-to-one pixel correspondence. Edge- and boundary-based variants (e.g., Canny or gradient-based overlap) attempt to improve robustness but are inconsistent under shadows, lighting variations, and transient objects, and degrade under minor spatial misalignments. Learned feature embeddings provide stronger invariance, but introduce non-trivial compute and latency overhead, which is undesirable in our setting since the similarity check is executed for \emph{every} incoming frame and must satisfy strict real-time constraints.

\begin{table}[t]
\centering
\small

\caption{\footnotesize Model complexity \cite{survey_1, survey_2, survey_3} and latency comparison. ML-based models have latency $\sim$77-90\,ms/frame on remote BS node\textsuperscript{\ref{note2}} (as shown in table), while our histogram check takes $\sim$3\,ms/frame on AV node\textsuperscript{\ref{note1}}. Even with this large runtime gap, the similarity outcomes (represented by CR-compute cache rate) are close. Histogram based method have CR of 0.79, which that of ML-based methods varies between 0.46 to 0.84.}
\renewcommand{\arraystretch}{0.9}
\setlength{\tabcolsep}{3pt}

\begin{tabular}{
    p{2.4cm} 
    >{\raggedleft\arraybackslash}p{1.3cm} 
    p{1.6cm} 
    >{\raggedleft\arraybackslash}p{1.4cm}
    >{\raggedleft\arraybackslash}p{1.1cm}
}
\toprule
\textbf{Method} & \textbf{Params} & \textbf{Type} & \textbf{Time (ms)} & \textbf{CR} \\
\midrule
Histogram (ours) & 0 & hand-crafted & $\sim 3$ & $\sim 0.79$\\
\midrule
MobileNetV3-S      & $\sim 2.5$M  & CNN  & $\sim 87$ & $\sim 0.84$\\
EfficientNet-B0    & $\sim 5.3$M  & CNN  & $\sim 77$ & $\sim 0.46$\\
ResNet-18          & $\sim 11.7$M & CNN  & $\sim 90$ & $\sim 0.86$\\
Swin-T             & $\sim 28$M   & ViT  & $\sim 81$ & $\sim 0.62$\\
ConvNeXt-Tiny      & $\sim 28$M   & CNN  & $\sim 80$ & $\sim 0.55$\\
DINOv2 ViT-S/14    & $\sim 21$M   & ViT  & $\sim 83$ & $\sim 0.72$\\
\bottomrule
\end{tabular}

\label{tab:complexity}
\vspace{-0.3cm}
\end{table}

Histogram-based matching occupies a middle ground between these extremes. As shown in \autoref{tab:complexity}, ML-based similarity models incur $\sim$77-90\,ms per frame (on remote BS node\textsuperscript{\ref{note2}}), whereas the histogram module requires only $\sim$3\,ms per frame (on AV node\textsuperscript{\ref{note1}}). Moreover, our BS-side perception pipeline already executes a YOLOv11 model, which itself requires approximately $\sim$8-15\,ms per frame. Employing an additional ML-based similarity model that is comparable to or heavier than the perception model offers limited practical benefit and unnecessarily increases end-to-end latency.

Despite this large computational gap, the similarity decisions between the proposed model and ML-based models are very similar. For example, a majority ($\ge$ half) of models declare frames similar in 76.43\% of frames (compared to our proposed model which considers 79.20\% frames similar; in the next section, we analyse why it outperforms all methods). This suggests that ML-based similarity provides limited additional discriminative value for cache reuse decisions relative to its cost.

We therefore adopt histogram-based matching, which provides the best trade-off for on-board caching due to: (a) robustness to spatial misalignment, as histograms discard positional information; (b) robustness to local noise and partial occlusions, since transient objects affect only a small fraction of bins; and (c) low and predictable computational overhead, enabling real-time and deployable similarity checks. These properties make histogram-based matching well-suited for our proposed \textit{DriveCache}’s lightweight, safety-aware on-board reuse mechanism.

\subsubsection{Histogram-based similarity}
We use four histogram-based measures, split into: \textit{similarity-based} (higher value indicates more similar) and \textit{distance-based} (lower value indicates more similar). \emph{Correlation} (similarity, $[-1,1]$) quantifies how strongly corresponding bins co-vary, making it sensitive to overall distribution shape. \emph{Intersection} (similarity, typically $[0,1]$) measures direct overlap by summing per-bin minima, emphasizing shared mass between distributions. \emph{Chi-square} (distance, $[0,\infty)$) measures divergence by penalizing bin-wise differences normalized by expected mass, amplifying mismatches in low-count bins. \emph{Bhattacharyya} (distance, typically $[0,1]$) summarizes distributional overlap via the Bhattacharyya coefficient and converts it to a distance, yielding a smooth notion of similarity for normalized histograms\cite{hist_1,hist_2}.

\subsection{DriveCache Approach}

\begin{algorithm}[t]
\caption{DriveCache Controller}
\label{alg:module_main_controller}
\DontPrintSemicolon
\footnotesize
\SetKwInOut{Input}{Inputs}
\SetKwInOut{State}{State}
\SetKwInOut{Output}{Output}
\SetKwInOut{Initialize}{Initialize}
\SetKwFunction{CacheMode}{CacheMode}          
\SetKwFunction{LiveWindowMode}{LiveWindowMode}

\Input{
  Live frames $f^{\text{live}}_1,\dots,f^{\text{live}}_N$; Pre-downloaded frames $f^{\text{pd}}_1,\dots,f^{\text{pd}}_N$; Pre-downloaded detections $R^{\text{pd}}_1,\dots,R^{\text{pd}}_N$; Window $W$ of recent similarity scores (size $|W|$); $K\gets$ strictness; $\delta\gets$\texttt{LIVE\_WINDOW} limit; $\alpha \gets$ threshold for histogram based comparison}
\Output{Detection result used for each frame (compute cached reuse or BS inference)}

\Initialize{$\alpha \gets 0.5$; \texttt{mode}$\gets$\texttt{CACHE}; \texttt{liveCount}$\gets 0$}

\For{\textnormal{each incoming frame index} $i = 1, 2, \cdots, N$}{
  Receive live frame $f^{\text{live}}_i$\;

  $Hist(f^{\text{live}}_i)\gets$ generate histogram for $f^{\text{live}}_i$

  \If{\textnormal{execution} \texttt{mode} \textnormal{is} \texttt{CACHE}}{

  Retrieve corresponding cached frame $f^{\text{pd}}_i$ of same geo-tagged location and cached detection result $R^{\text{pd}}_i$\;

  $Hist(f^{\text{pd}}_i)\gets$ generate histogram for $f^{\text{pd}}_i$

   $s_i \gets \CheckSim(Hist(f^{\text{live}}_i), Hist(f^{\text{pd}}_i))$\;

    Invoke \CacheMode{$s_i$, $\alpha$} using \autoref{alg:module_cache_mode}\;
  }
  \ElseIf{\textnormal{execution} \texttt{mode} \textnormal{is} \texttt{LIVE\_WINDOW}}{
    
     $s_i \gets \CheckSim(Hist(f^{\text{live}}_i), Hist(f^{\text{live}}_{i-1}))$\;
     
    \texttt{liveCount} $\gets$ Invoke \LiveWindowMode{$s_i$, $\alpha$, \texttt{liveCount}} using \autoref{alg:module_live_window}\;

    \If{\texttt{\textnormal{the value of} liveCount} \textnormal{is} $\delta$}{
    \texttt{mode} $\gets$ \text{CACHE}\\
    \texttt{liveCount} $\gets 0$
    }
    \Else{
    \texttt{liveCount} $\gets$ \texttt{liveCount} $+1$
    
    }

  }
    
$\alpha \gets$ mean($W$) $\pm$ $K \cdot$std.dev.($W$) \tcp{Threshold Update} 

  Update $W$ by replacing the oldest similarity value with $s_i$

  \KwRet
}
\end{algorithm}

\begin{algorithm}[t]
\caption{\texttt{CACHE} Mode (Live and Pre-downloaded Frame)}
\label{alg:module_cache_mode}
\footnotesize
\DontPrintSemicolon
\SetKwInOut{Input}{Inputs}
\SetKwInOut{State}{State}
\SetKwInOut{Output}{Output}
\SetKwFunction{Sim}{Sim}
\SetKwFunction{BSYOLO}{BSYOLO}
\SetKw{KwRet}{return}

\Input{
  $s_i \gets$ Similarity score between $f^{\text{live}}_i$ and $f^{\text{pd}}_{i}$, $\alpha$}

\Output{
  Detection result used for frame $i$}

\If{$f^{\text{live}}_i$ \textnormal{and} $f^{\text{pd}}_i$ \textnormal{are similar based on the value of $\alpha$ and $s_i$}}{
  {\tiny\tcp{Compute Cache hit: live frame similar to pre-downloaded frame}}
  Use cached detection $R^{\text{pd}}_i$ for AV control\;
  \KwRet
}
\Else{
  {\tiny\tcp{Compute Cache miss}}
  $R^{\text{live}}_i \gets$ send $f^{\text{live}}_i$ to BS and obtain YOLO inference
  
  Use $R^{\text{live}}_i$ for AV control\;
  
  \texttt{mode} $\gets$ \texttt{LIVE\_WINDOW}\;
  \KwRet
}

\end{algorithm}

\begin{algorithm}[t]
\caption{\texttt{LIVE\_WINDOW} Mode (Consecutive Live Frames)}
\label{alg:module_live_window}
\footnotesize
\DontPrintSemicolon
\SetKwInOut{Input}{Inputs}
\SetKwInOut{State}{State}
\SetKwInOut{Output}{Output}
\SetKwFunction{Sim}{Sim}
\SetKwFunction{BSYOLO}{BSYOLO}
\SetKwFunction{CacheMode}{CacheMode} 
\SetKw{KwRet}{return}

\Input{
  $s_i \gets$ Similarity score between $f^{\text{live}}_i$ and  $f^{\text{live}}_{i-1}$, $\alpha$, \texttt{liveCount}}

\Output{
  Detection result used for frame $i$}

\texttt{liveCount} $\gets$ 0\;
\If{$f^{\text{live}}_i$ \textnormal{and} $f^{\text{live}}_{i-1}$ \textnormal{are similar based on the value of $\alpha$ and $s_i$}}{
  {\tiny\tcp{Compute Cache hit: consecutive live frames are similar}}
  Use cached detection $R^{\text{live}}_{i-1}$ for AV control\;
  \KwRet
}
\Else{
 {\tiny\tcp{Compute Cache miss}}
  $R^{\text{live}}_i \gets$ send $f^{\text{live}}_i$ to BS and obtain YOLO inference
  
  Use $R^{\text{live}}_{i}$ for AV control\;

  \KwRet 
}

\end{algorithm}

\autoref{alg:module_main_controller} presents the top-level \textit{DriveCache} controller executed on the AV for each incoming camera frame. For a given route, the AV first \emph{pre-downloads} geo-tagged frames $f^{\text{pd}}_1,\dots,f^{\text{pd}}_N$ and their corresponding cached detections $R^{\text{pd}}_1,\dots,R^{\text{pd}}_N$ from the BS. Here, $R^{\text{pd}}_i$ denotes the perception output (e.g., using YOLO detections and depth estimates) previously computed for the same route and stored at the BS, which can be reused by subsequent trips via pre-downloading. The controller operates in two modes: (i) \texttt{CACHE} mode (\autoref{alg:module_cache_mode}) and (ii) \texttt{LIVE\_WINDOW} mode (\autoref{alg:module_live_window}). \textit{DriveCache} controller uses a global variable \texttt{mode} to keep track of current mode of execution, and a counter \texttt{liveCount} to keep track of \texttt{LIVE\_WINDOW} horizon limit.

In \texttt{CACHE} mode, the AV performs a geo-aligned comparison between the live frame $f^{\text{live}}_i$ and its pre-downloaded counterpart $f^{\text{pd}}_i$ using histogram-based similarity. Specifically, it computes histograms $Hist(f^{\text{live}}_i)$ and $Hist(f^{\text{pd}}_i)$ and evaluates
$s_i = \CheckSim\!\big(Hist(f^{\text{live}}_i), Hist(f^{\text{pd}}_i)\big)$ (see \texttt{line 7} of \autoref{alg:module_main_controller}). If $s_i$ satisfies the current threshold, the frame is treated as a compute-cache hit, and the AV directly reuses $R^{\text{pd}}_i$ for control without contacting the BS (\texttt{lines 1-4} of \autoref{alg:module_cache_mode}). Otherwise, the frame is a compute-cache miss: the AV offloads $f^{\text{live}}_i$ to the BS, receives a fresh result $R^{\text{live}}_i$ from the YOLO-based pipeline, and uses it for control. A miss also triggers a mode switch from \texttt{CACHE} to \texttt{LIVE\_WINDOW} (\texttt{lines 5-10} of \autoref{alg:module_cache_mode}).

Interestingly, we observe that when $f^{\text{live}}_i$ and $f^{\text{pd}}_i$ are strongly mismatched at a given location (e.g., due to a transient object or short-term scene change), several subsequent frames in that neighborhood may also deviate from their pre-downloaded counterparts. To avoid repeatedly offloading such consecutive frames, \textit{DriveCache} enters \texttt{LIVE\_WINDOW} mode after a miss and temporarily exploits temporal redundancy within the live stream. In this mode, the AV compares consecutive live frames:
$s_i = \CheckSim\!\big(Hist(f^{\text{live}}_i), Hist(f^{\text{live}}_{i-1})\big)$ (see \texttt{line 10} of \autoref{alg:module_main_controller}),
and leverages the fact that a fresh BS result is already available for the previous live frame, $R^{\text{live}}_{i-1}$. If $f^{\text{live}}_i$ is similar to $f^{\text{live}}_{i-1}$ under the current threshold, \textit{DriveCache} reuses $R^{\text{live}}_{i-1}$ for frame $i$ without invoking the BS (\texttt{lines 1-5} in \autoref{alg:module_live_window}). If the consecutive frames are dissimilar, the AV offloads $f^{\text{live}}_i$ to obtain a new $R^{\text{live}}_i$ and uses it for control (\texttt{lines 6-10} in \autoref{alg:module_live_window}). After processing $\delta$ number of frames in \texttt{LIVE\_WINDOW} mode, the controller switches back to \texttt{CACHE} mode and resumes geo-aligned matching against pre-downloaded frames.

\begin{figure}
    \centering
    \includegraphics[scale=0.8]{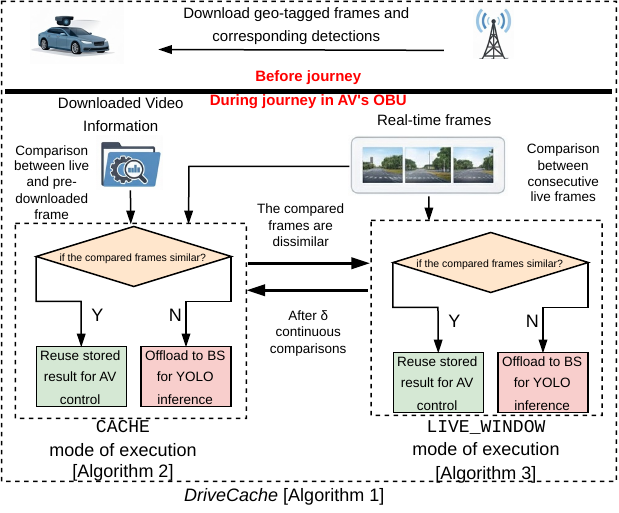}
    \caption{\footnotesize
Flowchart of the proposed \textit{DriveCache} pipeline. The process begins with the incoming real-time AV camera frame and the corresponding pre-downloaded (geo-tagged) cached frame, and ends in one of the two outcomes: (a) \textit{cache hit}-reuse the precomputed perception result for AV control when the frames are sufficiently similar; or (b) \textit{cache miss}-offload the live frame to the BS for inference when the frames are not similar.}
\vspace{-.5cm}
\label{fig:fc}
\end{figure}

In summary, \texttt{CACHE} mode exploits spatial redundancy across trips via live-versus-pre-downloaded comparison, while \texttt{LIVE\_WINDOW} mode exploits short-term temporal redundancy within a trip via live-versus-live comparison, both governed by the same histogram-based similarity engine. It is represented in terms of a flowchart in \autoref{fig:fc}.

\subsubsection{Choosing the value of $\delta$}
In our prototype, the horizon of the \texttt{LIVE\_WINDOW} mode is set to $\delta = 10$ frames. The end-to-end processing delay and the available safety margin within the human reaction time guide this choice. Empirically, the measured per-frame processing delay, including histogram computation, similarity evaluation, and BS offloading with YOLO inference when required, is approximately $\sim$30\,ms. A live window of 10 frames therefore spans about $10 \times 30\,\text{ms} \approx 300\,\text{ms}$, which remains well below a conservative human reaction time of $\sim$500\,ms. Consequently, even in the worst-case scenario where a false similarity decision occurs within the live window, a sufficient safety buffer is maintained.

To further bound risk, the controller enforces a mandatory re-check against the pre-downloaded frame after $\delta$ consecutive live-frame comparisons. Specifically, after processing $\delta$ frames in \texttt{LIVE\_WINDOW} mode, the controller switches back to \texttt{CACHE} mode, and the next frame is again compared against its geo-aligned pre-downloaded counterpart (see \texttt{lines 12-16} of \autoref{alg:module_main_controller}). This design caps the maximum number of consecutive frames that may reuse potentially stale detections while keeping the BS offloading rate low.

\subsubsection{Choosing the threshold}
Given a similarity score $s_i$ between a pair of frames, either live versus pre-downloaded or live versus live, \textit{DriveCache} applies a threshold $\alpha$ to decide whether cached perception results can be safely reused (see \texttt{line 17} of \autoref{alg:module_main_controller}). A fixed global threshold is brittle in response to changing lighting conditions, traffic density, and environmental noise. We therefore adopt an \emph{adaptive threshold} computed from a sliding window $W$ of recent similarity scores:

{\scriptsize
\begin{equation}
\alpha =
\begin{cases}
0.5, & \text{initialization}, \\[4pt]
\mathrm{mean}(W) + K \cdot \mathrm{std}(W), & \text{for similarity-type metrics (higher is similar)}, \\[4pt]
\mathrm{mean}(W) - K \cdot \mathrm{std}(W), & \text{for distance-type metrics (lower is similar)}.
\end{cases}
\end{equation}}
Here, $W$ stores the most recent similarity scores within the sliding window, and $K$ is a hyperparameter controlling the strictness of the reuse decision. For similarity-type histogram measures such as \emph{correlation} and \emph{intersection}, a frame pair is considered similar if $s_i \ge \alpha$. For distance-type measures such as \emph{chi-square} and \emph{Bhattacharyya distance}, a frame pair is considered similar if $s_i \le \alpha$. The window $W$ is updated online by discarding the oldest score and appending the latest $s_i$ \cite{threshold_1}.

This adaptive thresholding mechanism allows \textit{DriveCache} to automatically adjust to route-specific and environment-specific variability while maintaining conservative and reliable reuse of cached perception results.

\section{Experimental Setup}

We evaluate \textit{DriveCache} on a two-node testbed connected via a 5G router to emulate AV-BS operation. The AV node\footnote{\label{note1} Intel(R) Xeon(R) Gold 6230 CPU @ 2.10, GHz (CPU-only, no GPU)} emulates the on-board compute unit, and the remote BS node\footnote{\label{note2} Intel(R) Xeon(R) Gold 5318Y CPU @ 2.10, GHz and an NVIDIA A100 80, GB PCIe GPU} emulates the roadside base station.

The AV node performs a histogram-based similarity check for each incoming frame to determine whether to reuse or offload. On a compute cache miss, the frame is sent to the remote BS node for YOLO inference, and the detections are returned to the AV node for downstream control. The nodes communicate through a router with a 10 Gbps backhaul link.

\begin{figure}[t]
    \centering
    \includegraphics[scale = 0.33]{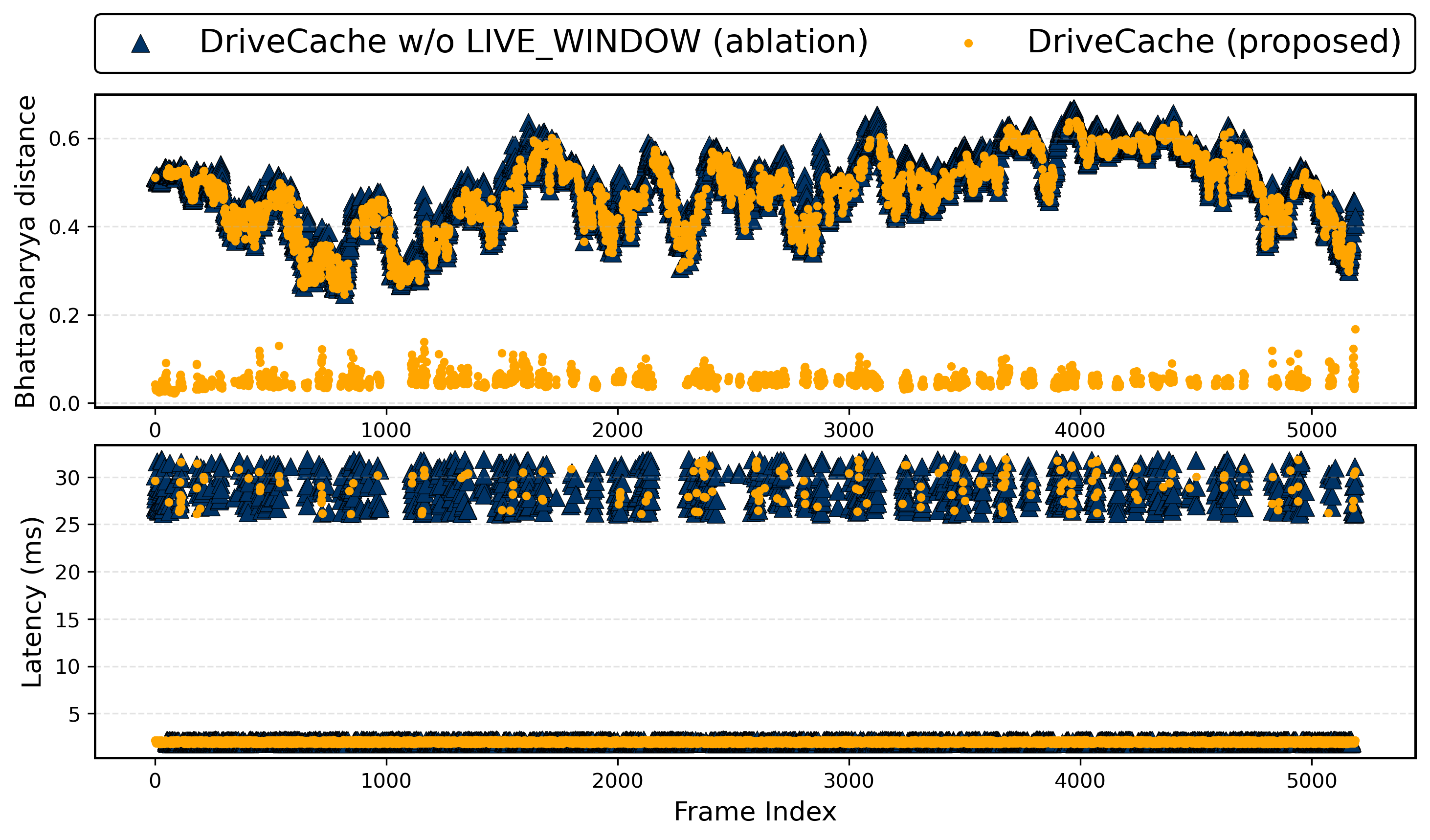}
    \caption{\footnotesize Variation of the Bhattacharyya distance, where lower values indicate higher similarity (top part of the figure) and the corresponding per-frame latencies (bottom part of the figure). Both results were evaluated on Road Scenario 1 with a 20-minute temporal gap.}
    \label{fig:sol_latency_sim_score_index}
\end{figure}

\begin{figure}[t]
    \centering
    \includegraphics[scale = .95]{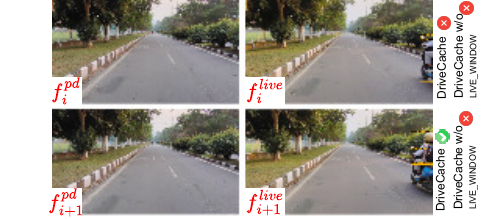}
    \caption{\footnotesize An example where both \textit{DriveCache} and \textit{DriveCache w/o \texttt{LIVE\_WINDOW}} classify a frame as dissimilar (top), followed by the next frame where \textit{DriveCache} detects similarity while \textit{DriveCache w/o \texttt{LIVE\_WINDOW}} still declares it dissimilar. \yesicon\ indicates similar frames, \noicon\ indicates non-similar frames.}
    \label{fig:sol_app_ex}
    \vspace{-.4cm}
\end{figure}

To capture realistic driving footage, we mount a vehicle-mounted GoPro camera and record videos under diverse road and traffic conditions. The recorded videos are converted into frame sequences and used to evaluate the effectiveness of the proposed on-board caching and offloading strategy under real-world visual variability. All videos are recorded at 30\,fps with resolution $1920 \times 1080$ in MP4 format. We provide the subset of the dataset at our \href{https://github.com/AdityaGupta2409/DriveCache}{Github repository}\footnote{https://github.com/AdityaGupta2409/DriveCache}.

\textit{Road conditions:}
We consider five road conditions: (i) Road Scenario~1 (BS video available at the same geo-route, with temporal gaps of 20~minutes and 1~week), (ii) Road Scenario~2 (BS video with temporal gaps of 20~minutes and 1~week), (iii) Circular/curvy road (BS video, same-day), (iv) High-traffic Scenario~1 (BS video, 20~minutes apart), and (v) High-traffic Scenario~2 (BS video, 20~minutes apart) (vi) Night Scenario~1 (BS video, same night), (vii) Night Scenario~1 (BS video, same night). Unless stated otherwise, we report detailed analysis using Road Scenario~1 with a 20-minute temporal gap, and we observe consistent trends across the remaining conditions. A consolidated summary across all scenarios is reported in \autoref{tab:scenario_comparison_three}.

\subsection{Approaches for Comparison}

We compare \textit{DriveCache} against two baseline approaches and one ablation of our method.

\textit{Baseline approaches:}
\begin{itemize}
    \item \textit{No Pre-download:} Every live frame is offloaded to the BS for YOLO inference; no result reuse is performed.

    \item \textit{MOTOCP (BS-side caching):} Inspired by Li \textit{et al.}~\cite{LiYumei2023}, caching and similarity checks are performed at the BS. Since the paper does not specify a concrete similarity mechanism for frame matching, we implement a BS-side variant that stores a set of representative (stand-out) frames and their corresponding perception outputs, and reuses them for similar incoming frames.
\end{itemize}

\textit{DriveCache variants:}
\begin{itemize}
    \item \textit{DriveCache w/o \texttt{LIVE\_WINDOW} (Ablation):} An ablation of our design that disables temporal live-to-live reuse. The AV only compares each live frame against its corresponding pre-downloaded cached frame; every cache miss triggers a BS inference.
\end{itemize}

\textit{Evaluation metrics:}
We report (i) \textit{compute cache rate} (CR): fraction of frames classified as similar ($\in[0,1]$); (ii) \textit{false positives} (FP): dissimilar pairs misclassified as similar by \textit{DriveCache}; (iii) end-to-end latency (mean and worst-case); (iv) \textit{scalability}: increase in concurrently served AVs under fixed BS capacity due to reduced effective request rate; and (v) \textit{bandwidth savings}: reduction in frames (or volume) transmitted to the BS versus \textit{No pre-download}.
 
\subsection{A Detailed Example}
\autoref{fig:sol_latency_sim_score_index} compares \textit{DriveCache} with \textit{DriveCache w/o \texttt{LIVE\_WINDOW}} on a representative trace (Road Scenario~1, 20-minute temporal gap). The similarity score is represented by Bhattacharyya distance (top plot of the figure). The \textit{DriveCache} classifies a larger fraction of frames as reusable (similar), whereas the ablation labels many of these as non-similar because it relies only on live-to-pre-downloaded matching.

The corresponding latency plot (bottom plot of the figure) shows the corresponding end-to-end delay per frame. Whether a frame becomes a compute cache hit or miss depends on the adaptive threshold, so both approaches exhibit a mix of low-latency hits and high-latency offloads. However, \textit{DriveCache} yields more low-latency points (concentrated near the bottom) than the ablation. This is primarily due to \texttt{LIVE\_WINDOW}, which enables additional reuse after a mismatch by exploiting short-term similarity between consecutive live frames, thereby avoiding repeated BS offloads and reducing latency.
In \autoref{fig:sol_app_ex}, we analyse how it improves the performance. The pair $(f^{\text{live}}_i, f^{\text{pd}}_i)$ is dissimilar for both approaches due to an object entering from the right, causing a BS offloading and generating a fresh BS inference for frame $i$. For the next frame, the ablation again compares $(f^{\text{live}}_{i+1}, f^{\text{pd}}_{i+1})$ and declares a cache miss. In contrast, \textit{DriveCache} switches to \texttt{LIVE\_WINDOW} mode, after the miss and compares $f^{\text{live}}_{i+1}$ with $f^{\text{live}}_i$. Since consecutive live frames are highly similar, it reuses the recently obtained BS result from frame $i$ and avoids additional offloads. This ability to exploit short-term temporal redundancy after a spatial mismatch explains why \textit{DriveCache} achieves higher reuse and lower latency than the ablation.


\subsection{Safety-Critical Correctness and Conservative Reuse Policy}
\label{subsec:gt}
We evaluate \textit{DriveCache} by using the BS-side YOLO pipeline as a conservative safety reference. We ensured that \textit{DriveCache} preserves all the safety-critical actions required under fresh BS inference.

The vehicle operates at $\sim$60\,km/h ($\approx 16$\,m/s). We define a \emph{33\,m safety horizon}, corresponding to $\approx 2$\,s of travel or $\sim 60$ frames at 30\,fps. This horizon captures the reaction-time window within which a newly appearing object must be detected to support timely braking or slowing decisions. We conduct experiments on predominantly unidirectional road segments to avoid confounding effects from oncoming traffic.

For each frame, we use YOLO detections within the 33\,m horizon to derive a binary \emph{reference safety label}: the frame is marked \emph{unsafe} if \emph{any} object is detected within 33\,m, and \emph{safe} otherwise. This definition intentionally biases the evaluation toward caution.

\textit{DriveCache} reuses cached perception results when histogram-based matching determines that the live frame is sufficiently similar to its geo-aligned, pre-downloaded counterpart. When reuse is triggered, we validate safety consistency by comparing the YOLO outputs of the live frame and the stored frame: if the detected objects within the horizon match in \emph{count}, \emph{class} and \emph{distance}, we assume the same driving action would be taken as in the cached case (e.g., braking/slowing due to the object). Otherwise, the frame is treated as requiring fresh processing, and the AV proceeds based on the updated perception outcome.

A \emph{false positive (FP)} by \textit{DriveCache} denotes a \emph{safety-violating reuse}, where cached results are reused despite a fresh YOLO inference requiring a conservative action (e.g., braking). False negatives only increase offloading cost and are therefore acceptable. So, we prioritize FP to be almost zero.

To characterize reuse safety, we measure YOLO consistency across frames. YOLO outputs agree for $75.67\%$ of \emph{live Vs.\ geo-aligned pre-downloaded} frame pairs, while agreement rises to $94.56\%$ for \emph{consecutive live frames}, indicating stronger temporal stability. This asymmetry motivates \textit{DriveCache}’s design: spatial reuse is admitted conservatively, while temporal reuse via \texttt{LIVE\_WINDOW} is allowed within a bounded horizon.

\autoref{tab:k_sensitivity} reports the effect of the threshold strictness parameter $K$ on cache rate (CR) and false positives (FP) across four histogram metrics. Smaller $K$ increases reuse but also FP, whereas larger $K$ reduces FP at the cost of CR, making $K$ a \emph{safety knob}. We select $K=1.0$, which achieves near-zero FP while maintaining a high CR. Similar trends hold across all metrics; we use Bhattacharyya distance in subsequent experiments. The idea is valid for all other approaches as well.

Overall, \textit{DriveCache} operates within a \emph{strict safety envelope}, enabling cached perception reuse only when safety-critical control decisions are preserved relative to a conservative BS-side reference.

\begin{table}[t] \centering \footnotesize \caption{\footnotesize Effect of threshold strictness parameter $K$ on cache rate (CR) and false positives (FP) for different histogram similarity metrics. We use \textit{Bhattacharyya} with $K=1$, and is marked in green.} \label{tab:k_sensitivity} \setlength{\tabcolsep}{4pt} \renewcommand{\arraystretch}{1.15} \begin{tabular}{|c|rr|rr|rr|rr|} \hline \multirow{2}{*}{\shortstack{\textbf{Value}\\\textbf{of} $K$}} & \multicolumn{2}{c|}{\textbf{Correlation}} & \multicolumn{2}{c|}{\textbf{Intersection}} & \multicolumn{2}{c|}{\textbf{Chi-Square}} & \multicolumn{2}{c|}{\textbf{Bhattacharyya}} \\ \cline{2-9} & \multicolumn{1}{c|}{\textbf{CR}} & \multicolumn{1}{c|}{\textbf{FP}} & \multicolumn{1}{c|}{\textbf{CR}} & \multicolumn{1}{c|}{\textbf{FP}} & \multicolumn{1}{c|}{\textbf{CR}} & \multicolumn{1}{c|}{\textbf{FP}} & \multicolumn{1}{c|}{\textbf{CR}} & \multicolumn{1}{c|}{\textbf{FP}} \\ \hline 0.5 & 0.912 & 0.982 & 0.892 & 0.801 & 0.884 & 0.856 & 0.918 & 0.872 \\ \hline 0.8 & 0.863 & 0.482 & 0.842 & 0.390 & 0.844 & 0.645 & 0.852 & 0.575 \\ \hline 1.0 & 0.814 & 0.002 & 0.812 & 0.202 & 0.786 & 0.00 & \cellcolor{green!20}0.792 & \cellcolor{green!20}0.00 \\ \hline 1.5 & 0.746 & 0.00 & 0.732 & 0.00 & 0.725 & 0.00 & 0.711 & 0.00 \\ \hline 2.0 & 0.684 & 0.00 & 0.678 & 0.00 & 0.653 & 0.00 & 0.636 & 0.00 \\ \hline \end{tabular} \end{table}

\subsection{Comparing Scalability}
\label{subsec:comp_scalable}

\begin{figure}[t]
    \centering
    \includegraphics[width=0.95\linewidth]{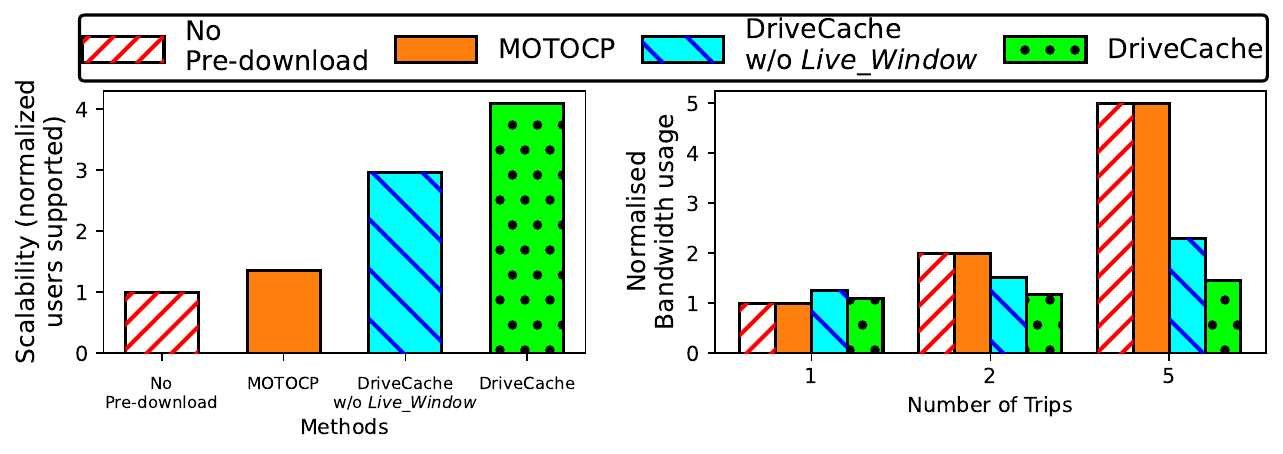}
    \caption{\footnotesize Normalized scalability gain of all the approaches (left) and normalized bandwidth usage versus the number of trips (right).}
    \label{fig:scalability_BW}
\end{figure}

\autoref{fig:scalability_BW} (left) shows the normalized scalability gain under the same BS compute capacity, with \textit{No pre-download} as the baseline. \textit{DriveCache} achieves the highest scalability, enabling the BS to serve \textit{4.81$\times$} more AVs. In comparison, \textit{DriveCache w/o \texttt{LIVE\_WINDOW}} achieves \textit{2.97$\times$}, while \textit{MOTOCP} achieves \textit{1.36$\times$}. These gains arise because \textit{DriveCache} reduces BS workload by filtering offloads on-board and further reusing results across consecutive live frames during mismatch periods. From the VECN perspective, higher scalability means that more vehicles can be served with the same infrastructure, improving cost efficiency and potential revenue.

\vspace{-.3cm}

\subsection{Measuring Bandwidth Savings}
\label{subsec:bandwidth_savings}

We evaluate communication savings by measuring the \emph{normalized} AV-BS bandwidth consumption as the number of trips over the same route increases (\autoref{fig:scalability_BW}, right). Bandwidth is normalized so that the \textit{No pre-download} baseline consumes 1 unit for a single trip. For a single traversal, \textit{No pre-download} and \textit{MOTOCP} are the most bandwidth-efficient because they incur no pre-download overhead. With repeated trips, however, approaches that leverage pre-downloaded content become increasingly bandwidth-efficient, since the one-time pre-download cost is amortized across trips, and fewer frames are offloaded due to cache hits. In contrast, \textit{MOTOCP} remains close to \textit{No pre-download} across trips because its caching is BS-side and does not reduce transmission of live frames from the AV.

\autoref{tab:scenario_comparison_three} further shows that cache rates remain stable even as the temporal gap between pre-downloaded and live videos increases (e.g., minutes versus a week). This indicates that the same pre-downloaded route content can be reused across multiple trips without significantly degrading similarity decisions, reinforcing the long-term bandwidth benefits of \textit{DriveCache}.

Accordingly, both \textit{DriveCache} and \textit{DriveCache w/o \texttt{LIVE\_WINDOW}} outperform the \textit{No pre-download} and \textit{MOTOCP} baseline starting from the second trip, with the gap widening as trips increase due to reduced uplink transmissions.
\subsection{Variation of Video Quality}
\label{subsec:video_quality}

We examine whether video compression affects the quality of \textit{DriveCache} decisions and end-to-end latency. We generate four versions of the same route videos with average per-frame sizes of 2.5\,MB, 1\,MB, 500\,KB, and 80\,KB (compressed). Across all the frame sizes, the similarity behavior remains essentially unchanged, i.e., the fraction of frames classified as similar is nearly constant. Consequently, we use 80\,KB as the default configuration to minimize storage and pre-download overhead. We further observe that similarity decisions are highly correlated across compression levels ($>99.7\%$ agreement).

This behavior is intuitive: aggressive compression primarily removes fine-grained visual details while preserving coarse scene structure and global appearance, similar to widely used photo compression systems (e.g., cloud photo storage services) that significantly reduce file size without noticeably altering the perceived scene content. For a full HD image frame, approximately 80KB of data is sufficient to preserve most of the frame's features. Since \textit{DriveCache} relies on histogram-based similarity rather than pixel-level correspondence, it only requires preservation of dominant visual distributions (e.g., background layout, road boundaries, large objects), not exact object textures or fine details. As a result, compression does not materially affect similarity decisions as long as the semantic scene composition remains intact.

Pre-downloading is practical for real route lengths. With 30\,fps videos recorded at $\sim$20\,km/h, caching a 20\,km route segment requires $\sim$8.2\,GB of on-board secondary storage under our dataset and compression settings; in practice, modern video encoders can further reduce this footprint without affecting similarity behavior.

\begin{figure}[t]
    \centering
    \includegraphics[width=0.95\linewidth]{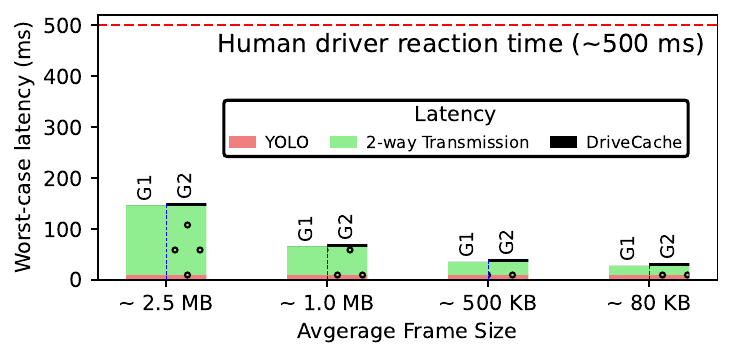}
\caption{\footnotesize Worst-case end-to-end latency across different average frame sizes (video qualities) for all approaches. The dashed horizontal line indicates the human driver reaction time ($\sim$500\,ms). Bars are grouped as: \textbf{G1} = No pre-download; \textbf{G2} = MOTOCP, \textit{DriveCache w/o LIVE\_WINDOW}, and \textit{DriveCache}. Each bar is decomposed into latency components (YOLO inference, two-way transmission, and \textit{DriveCache} overhead).}
\vspace{-.2cm}

    \label{fig:latency}
\end{figure}

\autoref{fig:latency} reports the \emph{worst-case} end-to-end latency across frame sizes. Worst-case latency remains stable across compression levels and stays well below the 500\,ms human reaction-time reference, indicating that compression does not introduce adverse latency spikes. \autoref{tab:mean_latency_quality} reports the corresponding \emph{mean} latency: across all compression levels, \textit{DriveCache} consistently achieves the lowest mean end-to-end delay (e.g., 8.03\,ms at 80\,KB), outperforming both baselines and the ablation without \texttt{LIVE\_WINDOW}. Overall, \textit{DriveCache} provides the best latency profile while remaining robust to aggressive video compression.


\begin{table}[t]
\centering
\caption{\footnotesize Mean end-to-end pipeline latency (ms) under different average frame sizes.}
\label{tab:mean_latency_quality}
\footnotesize
\setlength{\tabcolsep}{3.5pt}
\renewcommand{\arraystretch}{1.15}
\begin{tabular}{lcccc}
\toprule
\multirow{2}{*}{\textbf{Approach}} & \multicolumn{4}{c}{\textbf{Average Frame Size}} \\
\cmidrule(lr){2-5}
 & \textbf{2.5 MB} & \textbf{1 MB} & \textbf{500 KB} & \textbf{80 KB} \\
\midrule
No pre-download & 147.29 & 66.23 & 37.21 & 29.12 \\
MOTOCP          & 146.40 & 65.40 & 35.40 & 23.26 \\
DriveCache w/o \texttt{LIVE\_WINDOW} & 51.98 & 24.44 & 14.24 & 11.75 \\
DriveCache (Proposed) & 32.87 & 15.86 & 9.56 & 8.03 \\
\bottomrule
\end{tabular}
\vspace{-0.4cm}
\end{table}

\subsection{Variation of Car Speed}
We observe little to no change in cache behavior as vehicle speed varies. This is expected because frames are geo-tagged and matched by location (and travel direction), not by timestamp. Thus, higher speed mainly changes the \emph{temporal spacing} between successive geo-indices, but does not change which cached frame is selected for comparison at a given location. In our experiments, we use a cached video recorded at 20\,km/h and evaluate live runs up to 100\,km/h; the cache rate remains stable since the similarity decision is anchored to the same route locations. Any minor differences at higher speeds (e.g., motion blur or exposure changes) do not materially affect the histogram-based similarity signal in our dataset.

\subsection{Variation of Sliding Window Size $W$}
We use $W=50$ by default and vary it to assess the sensitivity of adaptive thresholding. Across a reasonable range of $W$, we observe no significant change in cache rate or false positives. This is because, along a fixed route, histogram similarity scores have relatively stable local statistics, so even moderate window sizes provide representative mean/variance estimates for threshold computation. Smaller $W$ value adapts faster but is slightly noisier, while larger $W$ value is smoother but adapts slowly. In our experiments, these effects essentially balance out, yielding similar decisions. We therefore set $W=50$ as a practical default that provides stable thresholds with minimal memory and update overhead.

\subsection{Performance Across Road and Traffic Scenarios}
\label{sec:scenario_results}

\autoref{tab:scenario_comparison_three} compares all approaches across diverse road and traffic conditions. Overall, \textit{DriveCache} (proposed) consistently yields the best performance trend: higher cache rate (CR) leads to fewer BS offloads, which in turn reduces mean latency and increases scalability. Bandwidth gain is not shown for other scenarios, but it is similar to \autoref{fig:scalability_BW} (right).

\textit{Road Scenarios (minutes vs.\ week gaps): }Across both road scenarios, the cache behavior remains stable even when the temporal gap between the pre-downloaded BS video and the live run increases. This indicates that the same cached route content can be reused across multiple trips without materially degrading the similarity decisions, preserving latency and scalability benefits over time.

\textit{Curvy road: }On curvy routes, caching is generally more effective because a larger portion of the AV's point of view video consists of persistent background structure (e.g., road geometry, boundaries, roadside context). This increases visual consistency at the same geo-tagged locations, improving reuse.

\textit{High-traffic scenarios: }In high-traffic conditions, all approaches experience reduced cache effectiveness due to increased scene dynamics and frequent changes in moving objects. Nevertheless, the performance of \textit{DriveCache} degrades less because \texttt{LIVE\_WINDOW} can exploit short-term temporal redundancy during localized mismatch periods, avoiding repeated BS invocations.

\textit{Night scenarios\footnote{For night-time scenarios, the pre-downloaded route videos were also recorded under night-time conditions to ensure consistent illumination during similarity matching.}: }At night, illumination changes introduce appearance shifts, which can reduce similarity. Despite this, \textit{DriveCache} still provides consistent gains over baselines, supported by histogram robustness and adaptive thresholding.

\begin{table}[t]
\centering
\scriptsize
\caption{\footnotesize Comparison of three approaches across road scenarios (DC-NO-LW: DriveCache without $\texttt{LIVE\_WINDOW}$; CR: compute cache rate; LAT: mean latency (ms); SCA: scalability against vanilla VEC; Temporal Gap: gap between the BS video and the live run). The above experiments were performed using \textit{Road Scenario 1}.}
\label{tab:scenario_comparison_three}
\setlength{\tabcolsep}{0.7pt}
\renewcommand{\arraystretch}{1.2}
\begin{tabular}{|p{1.9cm}|p{1.1cm}|c|c|c|c|c|c|c|c|c|}
\hline
\multirow{2}{=}{\centering \textbf{Road} \\ \textbf{Condition}}
& \multirow{2}{=}{\centering \textbf{Temporal}\\ \textbf{Gap}}
& \multicolumn{3}{|c|}{MOTOCP}
& \multicolumn{3}{|c|}{DC-NO-LW}
& \multicolumn{3}{c|}{DriveCache} \\ \cline{3-11}

& 
& \shortstack{\textbf{CR}}
& \shortstack{\textbf{Lat}}
& \shortstack{\textbf{SCA}}
& \shortstack{\textbf{CR}}
& \shortstack{\textbf{Lat}}
& \shortstack{\textbf{SCA}}
& \shortstack{\textbf{CR}}
& \shortstack{\textbf{Lat}}
& \shortstack{\textbf{SCA}}
 \\ \hline

\multirow{2}{=}{Road \\Scenario 1}
& 20 min
& 0.266 & 23.26 & 1.36 
& 0.663 & 11.75 & 2.97
& 0.792 & 8.03 & 4.81\\ \cline{2-11}

& 1 week
& 0.253 & 23.65 & 1.34
& 0.709 & 10.53 & 3.40
& 0.737 & 8.85 & 4.23 \\ \hline

\multirow{2}{=}{Road \\Scenario 2}
& 20 min
& 0.234 & 24.14 & 1.31
& 0.726 & 9.92 & 3.66
& 0.814 & 7.37 & 5.39 \\ \cline{2-11}

& 1 week
& 0.225 & 24.45 & 1.29
& 0.682 & 11.21 & 3.15
& 0.797 & 7.87 & 4.94 \\ \hline

Curvy Road
& Same-day
& 0.303 & 22.23 & 1.43
& 0.744 & 9.40 & 3.92
& 0.852 & 6.29 & 6.75 \\ \hline

Congested Road 1
& 20 min
& 0.132 & 27.16 & 1.15
& 0.494 & 16.64 & 1.98
& 0.755 & 9.08 & 4.09 \\ \hline

Congested Road 2
& 20 min
& 0.823 & 28.61 & 1.09
& 0.505 & 16.34 & 2.02
& 0.726 & 9.35 & 3.94 \\ \hline

Night Scenario 1
& 20 min
& 0.122 & 29.80 & 1.14
& 0.585 & 14.18 & 2.41
& 0.729 & 10.12 & 3.65 \\ \hline

Night Scenario 2
& 20 min
& 0.164 & 29.40 & 1.19
& 0.635 & 12.07 & 2.74
& 0.751 & 9.21 & 4.02 \\ \hline

\end{tabular}
\end{table}

\section{Conclusion and Future Work}
\label{sec:conclusion}

We proposed \textit{DriveCache}, an on-board compute-caching framework for vehicular edge computing that pre-downloads geo-tagged route frames and their BS-computed perception outputs, and performs lightweight histogram-based matching on the AV to filter offloads. \textit{DriveCache} combines geo-aligned reuse (\texttt{CACHE}) with bounded temporal reuse after mismatches (\texttt{LIVE\_WINDOW}). On a two-node AV-BS testbed across diverse road, traffic, and lighting conditions, \textit{DriveCache} reduces mean latency by \textit{66.26-78.22\%} and improves BS scalability by \textit{3.94-6.75$\times$} versus vanilla VEC, while maintaining a conservative safety envelope (near-zero false positives relative to the BS-side YOLO reference).

While \textit{DriveCache} demonstrates strong gains, its effectiveness may be impacted by lane drift, viewpoint shifts, weather and illumination changes, and long-term scene evolution (e.g., construction), which can reduce geo-aligned similarity. In future, we plan to investigate lightweight alignment, condition-aware adaptive thresholds, and compute cache refresh or drift-detection mechanisms to address such changes. We also plan to extend \textit{DriveCache} to multi-BS settings with handoff support and route-level prefetching.

\section{Acknowledgement}
We acknowledge the support of the 5G Use Case Lab, established jointly by the Department of Telecommunications, Govt. of India, and the Department of EEE, IIT Guwahati.


\scriptsize
\setstretch{0.8}
\bibliographystyle{IEEEtran}
\bibliography{main} 

\end{document}